\documentclass[fleqn,10pt]{JLA_article} 

\usepackage{lipsum}
\let\citep\parencite
\let\citet\textcite

\usepackage{amsmath}
\usepackage{amssymb}
\usepackage{graphicx}
\usepackage{booktabs}
\usepackage{multirow}
\usepackage{tabularx}
\usepackage{longtable} 
\usepackage{xcolor}
\usepackage{algorithm}
\usepackage{algpseudocode}
\usepackage{subcaption}
\usepackage{rotating}
\usepackage{pdflscape}
\usepackage{microtype}
\usepackage{cleveref} 
\usepackage{float} \setlist{nolistsep}
\usepackage{CJKutf8}
\providecommand{\fillnum}[1]{\textbf{[TBD]}}

\usepackage{hyperref} 
\hypersetup{hidelinks,colorlinks,breaklinks=true,urlcolor=color2,citecolor=color1,linkcolor=color1,bookmarksopen=false,pdftitle={Tracing Collaborative Knowledge Construction under GenAI Facilitation},pdfauthor={Yujing Zhang, Xianghui Meng, Conrad Borchers, Dragan Gašević, Jionghao Lin}}

\PaperTitle{Tracing Collaborative Knowledge Construction under GenAI Facilitation} 

\Authors{Yujing Zhang\textsuperscript{1}, Xianghui Meng\textsuperscript{2}, Conrad Borchers\textsuperscript{3}, Dragan Ga\v{s}evi\'{c}\textsuperscript{4}, Jionghao Lin\textsuperscript{5,*}}
\affiliation{\textsuperscript{1}The University of Hong Kong, Hong Kong SAR, China. Email: \href{mailto:zhangyujing@connect.hku.hk}{zhangyujing@connect.hku.hk}; ORCID: \href{https://orcid.org/0009-0009-3324-2501}{0009-0009-3324-2501}.} \affiliation{\textsuperscript{2}The University of Hong Kong, Hong Kong SAR, China. Email: \href{mailto:u3014272@connect.hku.hk}{u3014272@connect.hku.hk}; ORCID: \href{https://orcid.org/0009-0000-9421-8243}{0009-0000-9421-8243}.} \affiliation{\textsuperscript{3}Vanderbilt University, Nashville, TN, USA. Email: \href{mailto:c.borchers@vanderbilt.edu}{c.borchers@vanderbilt.edu}; ORCID: \href{https://orcid.org/0000-0003-3437-8979}{0000-0003-3437-8979}.} \affiliation{\textsuperscript{4}The University of Hong Kong, Hong Kong SAR, China. Email: \href{mailto:dgasevic@hku.hk}{dgasevic@hku.hk}; ORCID: \href{https://orcid.org/0000-0001-9265-1908}{0000-0001-9265-1908}.} \affiliation{\textsuperscript{5,*}Corresponding author. The University of Hong Kong, Hong Kong SAR, China. Email: \href{mailto:jionghao@hku.hk}{jionghao@hku.hk}; ORCID: \href{https://orcid.org/0000-0003-3320-3907}{0000-0003-3320-3907}.}


\Submitted{}
\Accepted{}
\Published{}

\Volume{1}
\Number{1}
\Pages{1---10}
\Doi{xxx-xxx-xxx}
\Notesname{Notes for Practice} 

\note{GenAI facilitators should be evaluated by how they support students' collaborative reasoning, not simply by how much discussion they generate. Under GenAI support, students' substantive messages were more likely to use evidence, evaluate, challenge, or revise ideas, but less likely to involve questions or proposals.}

\note{Educators and system designers should examine whether learner activity following a GenAI intervention aligns with its intended collaborative process. Learning analytics can provide process-level evidence for evaluating and refining facilitation.}

\note{GenAI facilitation could be adapted to the group's needs: requesting examples when ideas lack evidence, challenging claims when further evaluation is needed, inviting contributions when participation is limited, and summarising discussions when groups approach a decision. These are potential design strategies to be further evaluated.}

\Abstract{Collaborative knowledge construction is central to collaborative learning because learners build shared understanding by connecting, evaluating, and revising one another's ideas. Generative artificial intelligence (GenAI) systems increasingly facilitate group dialogue, yet little is known about how such support reshapes knowledge construction. Seventy-one students completed GenAI-supported and non-GenAI collaboration in a counterbalanced crossover design across 48 group sessions. Human contributions and GenAI facilitation behaviours were coded using theory-informed frameworks and analysed using multinomial mixed-effects modelling, Epistemic Network Analysis (ENA), and multilevel transition analysis. Under GenAI support, substantive learner messages were more likely to involve evidence use, evaluation, challenge, or repair, but less likely to involve questioning, explanation, proposing, or decision-making. ENA showed stronger connections between explanation and evaluation, evidence and evaluation, and challenge and repair under GenAI support, whereas non-GenAI discussions more strongly connected questioning with proposing and explanation with decision-making. Transition analysis showed selective alignment between facilitation behaviours and subsequent learner activity: example elicitation with evidence use, challenges with evaluation and repair, participation prompts with proposals and evaluation, and summaries with decision-making. The findings suggest a redistribution and reorganisation of collaborative knowledge-construction work and show how process-oriented learning analytics can inform facilitation design that balances targeted support with learner initiative.}

\begin{document}

\flushbottom 

\maketitle 


\thispagestyle{fancy} 


\section{Introduction}


\label{sec:introduction}

Generative artificial intelligence (GenAI) is increasingly part of collaborative learning, where conversational systems can participate in group dialogue not only as sources of information but also as facilitators \citep{tegos2016promoting,zhang_humanai_2027}. Facilitation supports learners in coordinating participation, negotiating different perspectives, and developing shared understanding. These processes are central to productive collaborative learning and group outcomes \citep{roschelle1995construction,suthers2006intersubjective,barron2003smart}. Before GenAI, such support commonly relied on human facilitation \citep{michaels2008deliberative}, scripted prompts and scaffolds \citep{hennessy2021supporting}, and rule-based conversational agents \citep{tegos2016promoting}. Understanding its role therefore requires examining how such facilitation shapes the collaborative construction of shared understanding.

This process is captured by theories of collaborative knowledge construction, which conceptualise learning as the development of knowledge through participants' engagement with one another's ideas \citep{gunawardena1997analysis,weinberger2006framework}. Learners construct knowledge as they articulate ideas, explain and justify reasoning, evaluate alternatives, challenge claims, revise earlier understandings, and integrate contributions into a developing shared understanding. From an intersubjective perspective, these contributions gain meaning through how they are interpreted, responded to, and connected with other contributions \citep{suthers2006intersubjective,stahl2006group}. Collaborative knowledge construction therefore concerns not only what learners contribute, but also how their contributions are organised in relation to one another within the discussion. When GenAI participates in this dialogue as a facilitator, it becomes part of the interactional context in which these knowledge-construction processes take place.

Despite the importance of collaborative knowledge construction in collaborative learning, empirical evidence on how GenAI facilitation relates to collaborative knowledge construction remains limited. Existing studies show that GenAI can reshape collaborative interaction, including the interaction patterns that emerge and the distribution of regulatory activity among human and AI participants \citep{feng2025group,zhang_humanai_2027}. However, these findings provide limited insight into how such changes are reflected specifically in learners' collaborative knowledge construction. It remains unclear whether GenAI facilitation is associated with differences in the kinds of knowledge-construction contributions learners make and how those contributions are organised within group discourse. Beyond these condition-level differences, less is also known about the knowledge-construction activity that follows particular forms of GenAI facilitation.


Understanding how GenAI facilitation relates to collaborative knowledge construction requires ways of representing collaborative activity that capture not only what learners contribute, but also how those contributions are organised and how learner activity develops around specific GenAI facilitation behaviours. This is a central learning analytics challenge: transforming observable traces of interaction into theoretically meaningful evidence about learning processes \citep{martinez2021you}. In collaborative learning, aggregate contribution frequencies can describe the composition of activity, but provide limited insight into how different forms of contribution are connected within group discourse. Learning analytics research has therefore increasingly examined the relational organisation of collaborative activity to reveal patterns that may not be visible from frequencies alone \citep{swiecki2020assessing,Wong2026Scaffolding}. GenAI facilitation introduces an additional analytical need because facilitation behaviours occur within the evolving discussion, making it important to account for the discourse state surrounding each event and examine the learner activity that follows. Bringing distributional, relational, and transition-based evidence together within a common theoretical representation of collaborative knowledge construction can therefore provide a richer basis for understanding and evaluating GenAI-supported collaboration.


Drawing on interactional perspectives of collaborative knowledge construction \citep{roschelle1995construction,suthers2006intersubjective,stahl2006group}, this study uses a process-oriented learning analytics approach to examine whether the composition and organisation of collaborative knowledge construction differ between GenAI-supported and non-GenAI collaboration. It also examines learner activity following six GenAI facilitation behaviours informed by Accountable Talk \citep{michaels2008deliberative} and the Teacher Scheme for Educational Dialogue Analysis (T-SEDA) \citep{hennessy2021supporting}. We address the following research questions:

\begin{itemize}

\item \textbf{RQ1:} Does the composition of collaborative knowledge construction differ between GenAI-supported and non-GenAI collaborative learning conditions, and if so, to what extent?

\item \textbf{RQ2:} Does the organisation of collaborative knowledge construction differ between GenAI-supported and non-GenAI collaborative learning conditions, and if so, in what ways and to what extent?

\item \textbf{RQ3:} How does collaborative knowledge-construction activity unfold following different GenAI facilitation behaviours?

\end{itemize}


This study makes three contributions to learning analytics. First, it shows that GenAI facilitation was associated with a shift in the relative composition of collaborative knowledge construction towards evidence use, evaluation, challenge, and repair, highlighting uneven changes across collaborative processes. Second, it shows the value of combining distributional and relational analyses: explanation was less prominent under GenAI support but more strongly connected with evaluation, revealing changes that contribution frequencies alone would obscure. Third, it identifies selective associations between facilitation behaviours and subsequent learner activity, providing process-level evidence for evaluating and refining specific facilitation strategies. More broadly, these findings suggest that GenAI facilitation can reconfigure how learners construct knowledge together and inform the design of support responsive to evolving collaborative needs.




\section{Related Work}
\label{sec:related-work}
\subsection{Collaborative Knowledge Construction through Group Discourse}
\label{sec:rw-knowledge-construction}
A central process in collaborative learning is the development of shared understanding through interaction. Roschelle and Teasley's notion of a joint problem space conceptualises collaboration as the coordinated construction and maintenance of a shared understanding of the problem \citep{roschelle1995construction}. From an intersubjective perspective, meaning is not simply contributed by individuals but develops through how participants interpret and respond to one another's contributions \citep{suthers2006intersubjective}. Stahl's account of group cognition similarly emphasises that knowledge can emerge through interaction at the group level rather than being reducible to individual cognition alone \citep{stahl2006group}. Collaborative knowledge construction can therefore be understood as an interactional process through which learners articulate, examine, negotiate, and revise ideas as shared understanding develops.

Collaborative knowledge construction depends on how participants take up and respond to one another's contributions. The significance of an explanation, proposal, or challenge depends partly on whether and how others engage with it through elaboration, evaluation, contestation, or revision. Barron's work on partner responsiveness illustrates this point by showing that the presence of a productive idea alone is insufficient when group members fail to engage with or build on that contribution \citep{barron2003smart}. Meaningful collaborative interaction similarly depends on reciprocal engagement with others' ideas rather than the mere exchange of information \citep{woo2007meaningful}. Because shared understanding develops cumulatively across interaction, the meaning and function of a contribution also depend on what precedes it and how subsequent contributions take it up. Group discourse therefore provides an important source of evidence for examining how knowledge is constructed across contributions made by different participants.

Empirical studies have operationalised collaborative knowledge construction through observable discourse functions such as questioning, elaboration, negotiation, and integration \citep{hmelosilver2003analyzing,hou2011analyzing}. However, contribution types capture only one aspect of this process. Collaborative knowledge construction also depends on how contributions become connected across participants and how these connections develop over the course of interaction \citep{suthers2006intersubjective,barron2003smart}. This provides a theoretical rationale for examining not only which forms of contribution occur, but also their relational and temporal organisation \citep{reimann2009time,swiecki2020assessing}. 

\subsection{GenAI Facilitation in Collaborative Learning}
\label{sec:rw-genai-facilitation}


Given the interactional nature of collaborative knowledge construction discussed in Section~\ref{sec:rw-knowledge-construction}, GenAI is increasingly used to facilitate the group dialogue through which learners articulate, examine, and respond to one another's ideas \citep{dearaujo2025collaborative,tang2026dialogic,yang2026accountable}. Such facilitation builds on established forms of support, including teacher guidance, collaborative scripts, and conversational agents, which can elicit reasoning, coordinate participation, and encourage engagement with others' ideas \citep{jeong2016seven,fischer2013script}. Prior research has shown that different forms of facilitation can shape how learners share, process, and elaborate perspectives \citep{ouyang2024influence}. GenAI extends this design space by allowing facilitative support to be generated in relation to the evolving group discussion \citep{tang2026dialogic,yang2026accountable}.

Educational dialogue frameworks provide a theoretical basis for specifying the forms of interaction that such facilitation can support. Accountable Talk emphasises accountability to the learning community, standards of reasoning, and knowledge \citep{michaels2008deliberative}, while the Teacher Scheme for Educational Dialogue Analysis (T-SEDA) identifies dialogic practices such as inviting reasoning, building on ideas, and coordinating perspectives \citep{hennessy2021supporting}. These frameworks conceptualise facilitation through specific interactional functions intended to support productive dialogue.

GenAI creates new possibilities for implementing these functions by generating support in relation to the evolving group discussion. Recent studies have begun to apply dialogue-informed principles in this way. \citet{tang2026dialogic} developed a dialogic chatbot to support reasoning and argumentation, while \citet{yang2026accountable} examined GenAI-generated questions within activities structured by Accountable Talk. These studies also illustrate that GenAI can be incorporated into learning activities in diverse ways. Understanding its educational role therefore requires attention to how the technology is embedded within a particular instructional design \citep{weidlich2025chatgpt}, including the role assigned to the system and the functions through which that role is implemented \citep{wise2012precise}.

The present study draws on Accountable Talk and T-SEDA to define a GenAI facilitator role for collaborative learning. Accountable Talk provides principles for productive dialogue, while T-SEDA identifies observable dialogic practices, making it particularly suitable for specifying facilitation behaviours. Together, these frameworks informed six facilitation functions: Eliciting Reasoning, Eliciting Examples, Challenging Ideas, Inviting Participation, Summarising Discussion, and Guiding Task Transitions. Although these functions define the intended role of the facilitator, how this role is realised depends on how learners engage with facilitation within the unfolding discussion. Examining both broader patterns of collaborative knowledge construction and learner activity following specific facilitation behaviours therefore provides a basis for understanding how this role operates within group dialogue.

\subsection{Learning Analytics of Collaborative Processes}
\label{sec:rw-process-analytics}
Investigating collaborative knowledge construction requires representations of discourse that connect observable interaction with theoretically meaningful aspects of the collaborative process. \citet{martinez2021you} similarly argue that collaboration analytics should map group data onto constructs that support educational interpretation. From the perspective developed above, collaborative knowledge construction is both relational and developmental: contributions acquire meaning through their connections with other contributions, while shared understanding emerges through their unfolding across interaction. Distributional measures can characterise which forms of contribution are more or less prominent within a discussion, but they do not by themselves represent these relational and temporal dimensions \citep{reimann2009time,swiecki2020assessing}.

Relational organisation concerns how different forms of contribution connect within discourse, revealing how processes such as explaining, evaluating, and challenging are configured together rather than simply how often they occur \citep{swiecki2020assessing,zhang2022ena}. Temporal organisation concerns how these processes unfold over time, including the order in which contributions emerge and how one form of activity develops into or is followed by another \citep{reimann2009time,chen2014transitional}. These dimensions can be represented through complementary analytical approaches. Epistemic Network Analysis (ENA), for example, models co-occurrences among coded elements to represent the relational organisation of discourse \citep{zhang2022ena}, whereas temporal analytical approaches examine the ordering and conditional relationships among coded events \citep{chen2014transitional,tan2023ordered,saqr2025transition}. Prior studies illustrate the value of combining relational and temporal perspectives. \citet{ouyang2023ai} integrated ENA with hidden Markov models to characterise distinct collaborative patterns involving different configurations of communication and behaviour. \citet{Wong2026Scaffolding} combined heterogeneous interaction network analysis with sequential pattern mining, showing that maximal scaffolding was associated with broader dialogic engagement across collaborative problem-solving phases but also more extensive scripting behaviours.


Accordingly, the present study combines distributional, relational, and transition-based perspectives to examine collaborative knowledge construction under GenAI facilitation. Distributional analysis characterises which forms of knowledge-construction contribution are more or less prominent, relational analysis examines how these contributions are organised together in discourse, and transition analysis examines how subsequent learner activity varies across GenAI facilitation behaviours while accounting for the preceding contribution. Grounded in interactional perspectives of collaborative knowledge construction \citep{roschelle1995construction,suthers2006intersubjective,stahl2006group}, these analyses use a common representation of learner contributions to examine complementary aspects of the same collaborative process \citep{hmelosilver2003analyzing,martinez2021you}. This approach extends prior work integrating relational and temporal evidence to characterise collaborative processes \citep{ouyang2023ai,Wong2026Scaffolding} by examining both condition-level differences in collaborative knowledge construction under GenAI facilitation and event-level associations between specific facilitation behaviours and subsequent learner activity.




\section{Methods}

\subsection{Study Design and Procedure}
\label{sec:design-procedure}

The study employed a counterbalanced within-subjects crossover design to compare collaborative knowledge construction under GenAI-supported and non-GenAI conditions. Each participant took part in two group discussion sessions held one week apart and experienced both conditions. Participants were assigned in approximately equal numbers to one of two counterbalanced condition orders: one condition sequence received GenAI support in the first session and no GenAI support in the second, while the other condition sequence followed the reverse order. Different but parallel sets of collaborative tasks were used across the two sessions and were designed to be comparable in structure and difficulty.

\begin{figure}[htbp]
\centering
\includegraphics[width=0.9\linewidth]{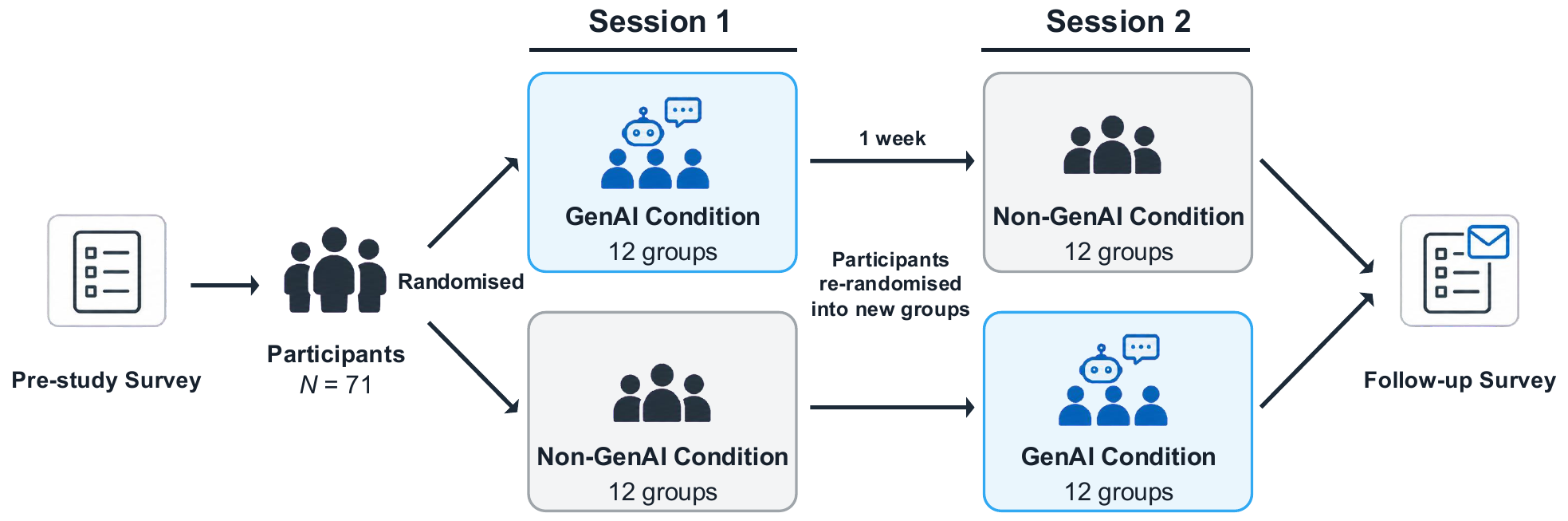}
\caption{Overview of the study design and procedure.}
\label{fig:study-procedure}
\end{figure}

The overall procedure is illustrated in Figure~\ref{fig:study-procedure}. All study activities were completed remotely. Before the first session, participants completed a pre-study survey in Qualtrics to provide demographic information. At the beginning of each session, participants were randomly allocated to groups and received written task instructions. Groups in the GenAI-supported condition collaborated through a customised platform integrating the GenAI facilitator into group dialogue, whereas groups in the non-GenAI condition used Microsoft Teams chat as an established environment for conventional online collaboration. Both platforms supported synchronous, text-based group communication, allowing participants to exchange messages, identify speakers, follow the chronological discussion, revisit earlier contributions, and respond to one another within a shared conversational space. Participants were reassigned to groups for the second session and completed the corresponding parallel task set under the alternate condition. Each session lasted approximately one hour.

\subsection{Participants}
A total of 71 university students participated in the study. Participants were aged between 18 and 35 years ($M = 23.73$, $SD = 3.65$), including 50 women, 20 men, and one participant who preferred not to disclose their gender. In terms of educational level, 12 participants were doctoral students, 35 were master's students, and 24 were undergraduate students. Most participants identified as Asian or Asian British ($n = 66$), while two identified as Mixed or multiple ethnic groups and three as White. For each session, the 71 participants were randomly allocated to 24 groups, consisting of 23 triads and one dyad. As participants were reassigned between sessions, this yielded 48 distinct group sessions across the study. Participants were recruited through opportunity sampling, primarily via social media. The study received ethical approval from the Human Research Ethics Committee of The University of Hong Kong (Ref. No. EA250843). 
All participants received information about the study and provided informed consent before participating.

\subsection{Group Tasks}\label{subsubsec88}
The group tasks were adapted from \citet{Woolley2010}, who assessed collective intelligence using tasks derived from McGrath's Task Circumplex \citep{mcgrath1984groups}. Given the time constraints and online setting of the present study, as well as our focus on dialogue-intensive collaboration, we selected two task types: group moral reasoning and negotiation over limited resources. Both required participants to articulate and justify their ideas, consider alternative perspectives, coordinate with other group members, and reach a shared decision, while differing in their emphasis on value-based judgement and practical planning.

Each one-hour session included one moral reasoning task and one route-planning task. The moral reasoning scenarios, \textit{Rowing Team Academic Misconduct Case} and \textit{AI Usage Academic Integrity Case}, required groups to evaluate competing considerations across five decision points and reach a reasoned group decision. The route-planning scenarios, \textit{Planning a Shopping Trip} and \textit{Survival Expedition Map}, required groups to integrate constraints such as resources, cost, quality, and time into a feasible shared plan. The full task materials are provided in the Supplementary Materials.\footnote{\label{fn:supplementary}\url{https://osf.io/5f64p/}.} 

Within each task type, the parallel scenarios were designed to involve comparable domain knowledge and reasoning demands. The two session-level task sets shared the same task structure, session duration, and joint submission requirements to support comparability in expected workload. Each task set was completed under both conditions, with condition order counterbalanced across participants. In the follow-up survey, participants rated relative session difficulty using the item ``Overall, how did the difficulty of the two sessions compare?'' on a five-point scale ranging from Session 1 much more difficult ($-2$) to Session 2 much more difficult ($+2$), with $0$ indicating equal difficulty. A Wilcoxon signed-rank test detected no significant deviation from zero ($V = 280$, $p = .15$), suggesting no systematic difference in perceived difficulty.

\subsection{Design of the GenAI Facilitator}
\label{subsec47}

\begin{figure}[htbp]
\centering
\includegraphics[width=0.8\linewidth]{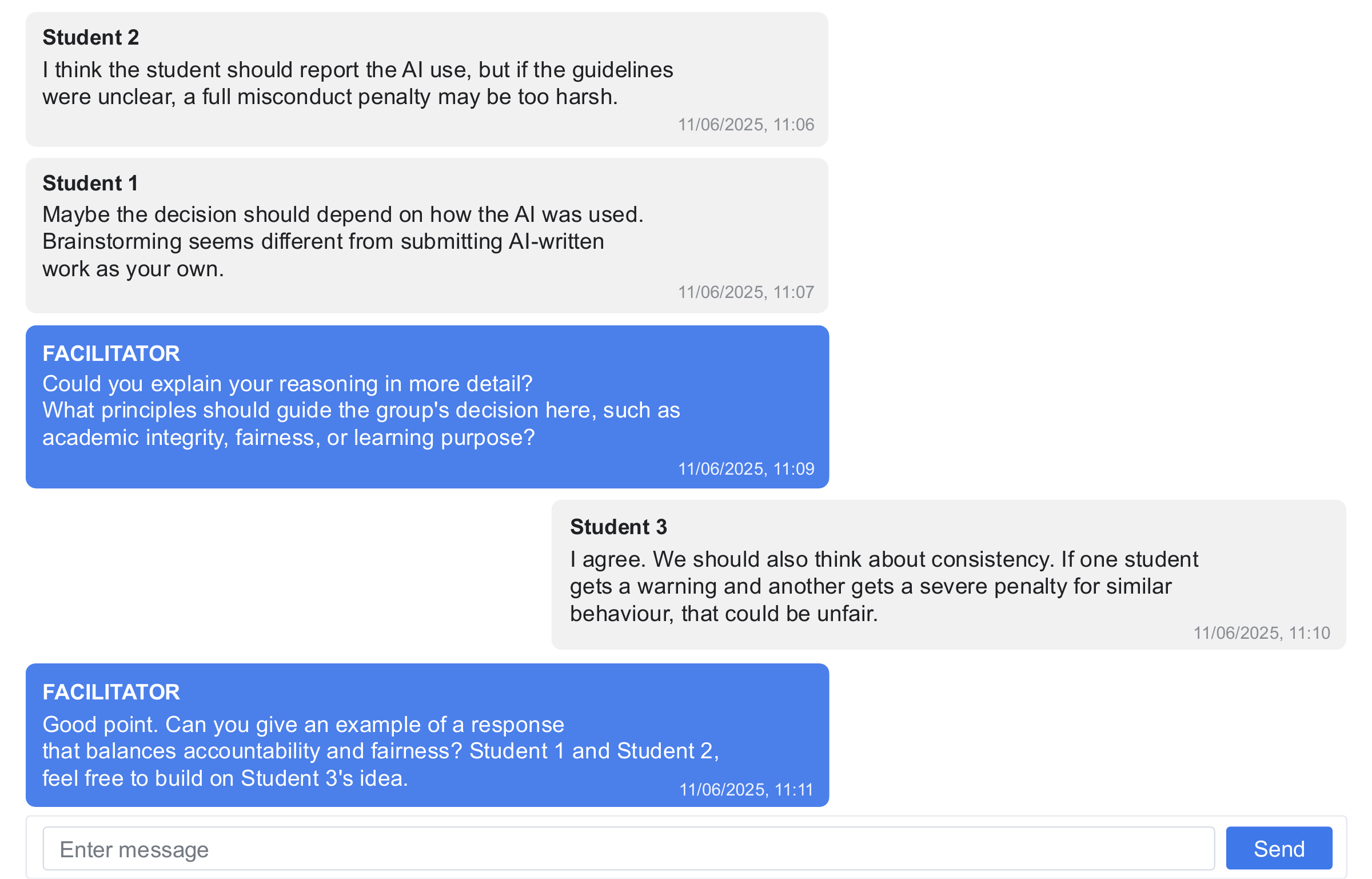}
\caption{User interface of the GenAI facilitator.}
\label{fig:chatbot-ui}
\end{figure}

The GenAI facilitator was implemented using OpenAI's GPT-4o API and integrated into an online platform for synchronous, text-based group collaboration. All group members and the chatbot interacted within a shared conversational space, as shown in Figure~\ref{fig:chatbot-ui}.

The system was designed as a facilitator rather than a domain tutor. Drawing on Accountable Talk \citep{michaels2008deliberative} and T-SEDA \citep{hennessy2021supporting}, it used six task-general facilitation behaviours to elicit reasoning and examples, challenge ideas, invite participation, summarise discussion, and guide task transitions. After each human message, the large language model received the updated dialogue context and determined whether and how to intervene, without requiring explicit learner requests. The facilitator was instructed to maintain neutrality, avoid unnecessary interruptions, and refrain from providing task solutions, leaving substantive reasoning and decision-making to participants. Table~\ref{tab:chatbot-behaviours} presents the six behaviours, their theoretical alignment, and representative prompts. The full facilitation instructions are provided in the Supplementary Materials.\textsuperscript{\ref{fn:supplementary}}

\begin{table*}[t]
\centering
\caption{GenAI Facilitation Behaviours, Theoretical Alignment, and Inter-Rater Reliability}
\label{tab:chatbot-behaviours}
\footnotesize
\renewcommand{\arraystretch}{1.0}
\setlength{\tabcolsep}{4pt}
\begin{tabularx}{\textwidth}{@{}>{\raggedright\arraybackslash}p{0.17\textwidth} >{\raggedright\arraybackslash}p{0.27\textwidth} >{\raggedright\arraybackslash}p{0.17\textwidth} >{\raggedright\arraybackslash}p{0.20\textwidth} >{\centering\arraybackslash}X@{}}
\toprule
\textbf{Facilitation Behaviour} & \textbf{Representative Prompt} & \textbf{Accountable Talk} & \textbf{T-SEDA} & \textbf{$\alpha$ (95\% CI)} \\
\midrule
Eliciting Reasoning & \textit{``Could you explain your reasoning in more detail?''} & Standards of Reasoning & Invite Reasoning & .86 [.80, .90] \\
\addlinespace[2pt]
Eliciting Examples & \textit{``Could you give an example?''} & -- & Invite Reasoning & .81 [.62, .94] \\
\addlinespace[2pt]
Challenging Ideas & \textit{``Is this always true?''} & Standards of Reasoning & Challenge & .84 [.80, .88] \\
\addlinespace[2pt]
Inviting Participation & \textit{``Great contribution earlier, [xxx]. What are your thoughts now?''} & Learning Community & Invite to Build on Ideas & .89 [.86, .92] \\
\addlinespace[2pt]
Summarising Discussion & \textit{``Let me summarise what we've discussed so far\ldots''} & -- & Coordination of Ideas and Agreement & .87 [.84, .90] \\
\addlinespace[2pt]
Guiding Task Transitions & \textit{``Let's move to the next task.''} & -- & Guide Direction & .92 [.89, .95] \\
\bottomrule
\end{tabularx}
\vspace{2pt}
\parbox{\textwidth}{\footnotesize\textit{Note.} T-SEDA = Teacher Scheme for Educational Dialogue Analysis. Category-level Krippendorff's $\alpha$ values were calculated by treating each facilitation behaviour as present versus absent. Ninety-five percent confidence intervals were estimated using 10,000 bootstrap resamples.}
\end{table*}

\paragraph{Coding procedure and reliability.} Each facilitator-authored message was assigned one mutually exclusive primary facilitation category based on its dominant function in the dialogue. Two researchers independently coded an initial subset, discussed ambiguous cases, and refined the category definitions and decision rules. After the codebook was finalised, both coders independently coded all facilitator-authored messages. Inter-rater reliability was calculated prior to adjudication using Krippendorff's $\alpha$. Overall reliability was $\alpha = .88$, 95\% CI [.86, .90], with category-specific estimates reported in Table~\ref{tab:chatbot-behaviours}. All disagreements were subsequently resolved through discussion. 

\subsection{Dialogue Data and Preprocessing}
\label{sec:data-preprocessing}

Dialogue logs were collected from the GenAI platform and Microsoft Teams for all study sessions and organised at the group-session level. Messages were ordered chronologically and linked to the corresponding participant, condition, session, and task. System-generated notifications, empty messages, duplicate records, and unreadable turns were removed prior to analysis. Task boundaries were preserved for the relational and transition analyses.

After preprocessing, the corpus comprised 48 group sessions and 2,686 human-authored messages, including 1,510 in the GenAI-supported condition and 1,176 in the non-GenAI condition. The GenAI-supported sessions additionally contained 1,338 facilitator-authored messages.

\subsection{Coding Collaborative Knowledge Construction}
\label{sec:ckc-coding}

To operationalise collaborative knowledge construction in the human-authored discourse, we developed a theory-informed coding scheme drawing on established conceptualisations of collaborative knowledge construction \citep{gunawardena1997analysis,roschelle1995construction,weinberger2006framework} and empirical studies of knowledge-construction discourse \citep{hmelosilver2003analyzing,hou2011analyzing,koh2010project,ouyang2024influence}. Across this literature, recurring discourse functions concerned how learners introduce, support, examine, revise, and consolidate ideas. These functions informed the initial categories, which were further refined for the present study. The resulting scheme comprised nine substantive contribution categories: Questioning, Explanation, Evidence Use, Proposal, Evaluation, Challenge, Repair, Summary, and Decision. An additional Other category captured messages that did not make a substantive contribution to collaborative knowledge construction. Table~\ref{tab:ckc-codes} presents the categories, operational descriptions, examples, and category-level inter-rater reliability estimates. 

Each human-authored message was treated as the coding unit and assigned a single category based on its dominant discourse function. Messages coded as Other were excluded from the substantive analyses, resulting in a final corpus of 2,178 human-authored messages.

\begin{table*}[t]
\centering
\caption{Coding Scheme and Inter-Rater Reliability for Collaborative Knowledge Construction}
\label{tab:ckc-codes}
\footnotesize
\renewcommand{\arraystretch}{1.0}
\setlength{\tabcolsep}{4pt}
\begin{tabularx}{\textwidth}{@{}>{\raggedright\arraybackslash}p{0.04\textwidth} >{\raggedright\arraybackslash}p{0.11\textwidth} >{\raggedright\arraybackslash}p{0.40\textwidth} >{\raggedright\arraybackslash}p{0.24\textwidth} >{\centering\arraybackslash}X@{}}
\toprule
\textbf{Code} & \textbf{Category} & \textbf{Description} & \textbf{Example} & \textbf{$\alpha$ (95\% CI)} \\
\midrule
Q & Questioning & Asking for information, clarification, explanation, or justification relevant to the ongoing discussion. & \textit{``Why do you think this option is better?''} & .86 [.82, .89] \\
\addlinespace[2pt]
E & Explanation & Providing conceptual, causal, procedural, or justificatory reasoning without explicitly invoking an identifiable source of evidence. & \textit{``This option would be better because it gives us more flexibility.''} & .89 [.87, .91] \\
\addlinespace[2pt]
EV & Evidence Use & Supporting or assessing a claim using identifiable evidence, including task information, case facts, examples, data, prior contributions, or external knowledge. & \textit{``The task says we only have 40 minutes, so this route would take too long.''} & .84 [.80, .88] \\
\addlinespace[2pt]
P & Proposal & Suggesting a candidate answer, solution path, strategy, route, or substantive next step for consideration by the group. & \textit{``We could choose Route B instead.''} & .88 [.85, .91] \\
\addlinespace[2pt]
EL & Evaluation & Assessing the correctness, adequacy, feasibility, usefulness, or quality of an existing idea, claim, or solution. & \textit{``That option seems feasible within the time limit.''} & .85 [.81, .89] \\
\addlinespace[2pt]
CH & Challenge & Explicitly disagreeing with, questioning the validity of, countering, or problematising an existing claim, proposal, or assumption. & \textit{``I don't think that works because we are assuming everyone has the same priority.''} & .83 [.79, .87] \\
\addlinespace[2pt]
R & Repair & Correcting or substantively revising a prior misunderstanding, claim, proposal, or solution after recognising an error, inconsistency, or ambiguity. & \textit{``Actually, I read that incorrectly. The limit is 50, not 60.''} & .82 [.77, .87] \\
\addlinespace[2pt]
S & Summary & Synthesising prior contributions or stating the group's current shared understanding without establishing final closure. & \textit{``So far, we agree that A is faster, but B is less expensive.''} & .83 [.67, .94] \\
\addlinespace[2pt]
D & Decision & Establishing, confirming, or committing to a collective answer, plan, route, or group position. & \textit{``Okay, let's go with Option B as our final answer.''} & .91 [.88, .94] \\
\addlinespace[2pt]
O & Other & Task-irrelevant, social, administrative, unreadable, or otherwise non-substantive messages that do not contribute to collaborative knowledge construction. & \textit{``I'll be back in a minute.''} & .94 [.92, .95]  \\
\bottomrule
\end{tabularx}
\vspace{2pt}
\parbox{\textwidth}{\footnotesize\textit{Note.} Examples are anonymised verbatim excerpts from participant dialogue. Category-level Krippendorff's $\alpha$ values were calculated by treating each category as present versus absent. Ninety-five percent confidence intervals were estimated using 10,000 bootstrap resamples. Messages coded as Other were excluded from subsequent substantive analyses.}
\end{table*}

\paragraph{Coding procedure and reliability.} Two researchers independently coded an initial subset of human-authored messages and discussed ambiguous cases to refine the category definitions and decision rules. After the codebook was finalised, both coders independently coded the full dataset. Inter-rater reliability was calculated prior to adjudication using Krippendorff's $\alpha$, with 95\% confidence intervals estimated from 10,000 bootstrap resamples. Category-specific estimates are reported in Table~\ref{tab:ckc-codes}; overall reliability across the nine substantive contribution categories was $\alpha = .87$, 95\% CI [.85, .88]. All disagreements were subsequently reviewed and resolved through discussion to produce the final coded dataset.


\subsection{Data Analysis}
\label{sec:data-analysis}

For RQ1, each substantive human-authored message was modelled using a multinomial mixed-effects model, with contribution category as the outcome and condition as the main fixed effect. Session, condition order, and task were included as covariates, with random intercepts for participant and group-session. Results were summarised using model-adjusted probabilities, GenAI-minus-non-GenAI probability differences, and 95\% confidence intervals, with Holm correction across the nine category-level contrasts. Sensitivity analyses examined an alternative participant-level condition random slope, exclusion of low-volume group sessions, and task-specific models for moral-reasoning and route-planning activities, focusing on the stability of effect directions and magnitudes.

For RQ2, Epistemic Network Analysis (ENA) was used to examine the relational organisation of knowledge-construction contributions \citep{shaffer2017quantitative,ouyang2023ai}. The nine contribution categories served as network nodes, with each group-session treated as an ENA unit and task boundaries preserved as separate conversations. Edges represented co-occurrences within a five-message moving window, used as the primary specification for local discourse context. ENA was implemented using the \texttt{rENA} package (version 0.3.1), with networks normalised for discourse volume and projected into a common ENA space. A condition-based means rotation was applied to distinguish the GenAI-supported and non-GenAI conditions, and condition-level mean and subtraction networks were used to visualise relational differences. Scores on the condition-oriented means-rotated dimension (MR1) were analysed using a multiple-membership linear mixed-effects model, with condition as the main fixed effect and session and condition order as covariates. Students contributing to each group session were represented as equally weighted random members. Given the condition-based rotation, the model results were interpreted as characterising between-condition separation along MR1 rather than providing an independent test of overall network differences. Edge differences were interpreted descriptively. Robustness to window size was assessed using three- and seven-message windows, alongside task-specific analyses and leave-one-group-session checks.

For RQ3, a Bayesian first-order multinomial mixed transition model examined learner activity following GenAI facilitation events \citep{malmberg2022monitoring,saqr2025transition}. Each transition event linked a GenAI facilitation message to the nearest preceding and first subsequent substantive human contribution within the same task. Events lacking either contribution were excluded, while consecutive facilitator messages were treated as separate events and could share the same learner contributions. This yielded 1,000 of the 1,338 facilitation events across 24 GenAI-supported group sessions.
The subsequent contribution category was modelled as a function of facilitation behaviour, with the preceding contribution category, task, and session included as covariates. Random intercepts for group-session and the student producing the subsequent contribution accounted for clustered and repeated observations. The model was estimated using \texttt{brms} (version 2.22.0; \cite{burkner2017brms}) as a Bayesian multinomial logistic model with weakly informative priors. Four Markov chain Monte Carlo chains yielded 8,000 post-warmup draws. Results were summarised using posterior-adjusted probabilities, 95\% credible intervals, and contrasts comparing each facilitation behaviour with the average of the remaining behaviours for the corresponding subsequent contribution. Because facilitation behaviours were generated adaptively, these estimates were interpreted as conditional associations.

For RQ1 and RQ2, model estimates were reported with standard errors, 95\% confidence intervals, test statistics, and $p$-values, alongside relevant random-effect variance components. For RQ3, convergence and sampling quality were assessed using $\widehat{R}$, bulk and tail effective sample sizes, divergent transitions, and maximum-treedepth events. All analyses were conducted in R (version 4.6.1).




\section{Results}
\label{sec:results}


\subsection{RQ1: Distribution of Knowledge-Construction Contributions}
\label{sec:results-rq1}

The multinomial mixed-effects model showed an overall association between condition and contribution category, Wald $\chi^2(8) = 113.35$, $p < .001$. As shown in Table~\ref{tab:rq1}, the GenAI-supported condition was characterised by lower adjusted probabilities of Questioning, Explanation, Proposal, and Decision, and higher probabilities of Evidence Use, Evaluation, Challenge, and Repair. Summary did not differ significantly between conditions.

The largest probability differences were observed for Proposal ($\Delta P = -.082$), Evaluation ($\Delta P = .081$), and Challenge ($\Delta P = .073$). The estimated random-intercept variances were 0.091 for participants ($SD = 0.301$) and 0.055 for group sessions ($SD = 0.235$). Sensitivity analyses showed broad robustness: alternative random-effects specifications and exclusion of low-volume group sessions preserved all nine condition-effect directions, while task-specific analyses retained all nine directions in moral reasoning and eight of nine in route planning. Overall, the results indicate a shift in the relative composition of learners' knowledge-construction contributions under GenAI facilitation, with directional stability across sensitivity analyses but some task-specific variation in effect magnitude.

\begin{table}[t]
\centering
\caption{Model-Adjusted Probabilities of Knowledge-Construction Contributions by Condition}
\label{tab:rq1}
\footnotesize
\renewcommand{\arraystretch}{1.0}
\setlength{\tabcolsep}{3.5pt}
\begin{tabular}{lrrrrr}
\toprule
\textbf{Contribution} & \textbf{GenAI} & \textbf{Non-GenAI} & \textbf{$\Delta P$} & \textbf{95\% CI} & \textbf{$p_{\mathrm{Holm}}$} \\
\midrule
Questioning  & .085 & .145 & $-.060^{***}$ & [-.090, -.030] & $< .001$ \\
Explanation  & .230 & .289 & $-.059^{*}$   & [-.101, -.016] & .028 \\
Evidence Use & .120 & .084 & $ .036^{*}$   & [ .007,  .065] & .0497 \\
Proposal     & .144 & .226 & $-.082^{***}$ & [-.119, -.045] & $< .001$ \\
Evaluation   & .138 & .057 & $ .081^{***}$ & [ .048,  .114] & $< .001$ \\
Challenge    & .123 & .050 & $ .073^{***}$ & [ .043,  .102] & $< .001$ \\
Repair       & .094 & .041 & $ .054^{***}$ & [ .030,  .077] & $< .001$ \\
Summary      & .004 & .015 & $-.011$       & [-.026,  .003] & .127 \\
Decision     & .062 & .093 & $-.031^{*}$   & [-.057, -.005] & .0497 \\
\bottomrule
\end{tabular}
\vspace{2pt}
\parbox{\linewidth}{\footnotesize\textit{Note.} Values are model-adjusted probabilities. $\Delta P$ represents the GenAI-supported probability minus the non-GenAI probability. Holm correction was applied across the nine category-level condition contrasts. $^{*}p_{\mathrm{Holm}} < .05$. $^{**}p_{\mathrm{Holm}} < .01$. $^{***}p_{\mathrm{Holm}} < .001$.}
\end{table}

\subsection{RQ2: Relational Organisation of Knowledge-Construction Contributions}
\label{sec:results-rq2}

\begin{figure*}[t]
\centering
\includegraphics[width=\textwidth]{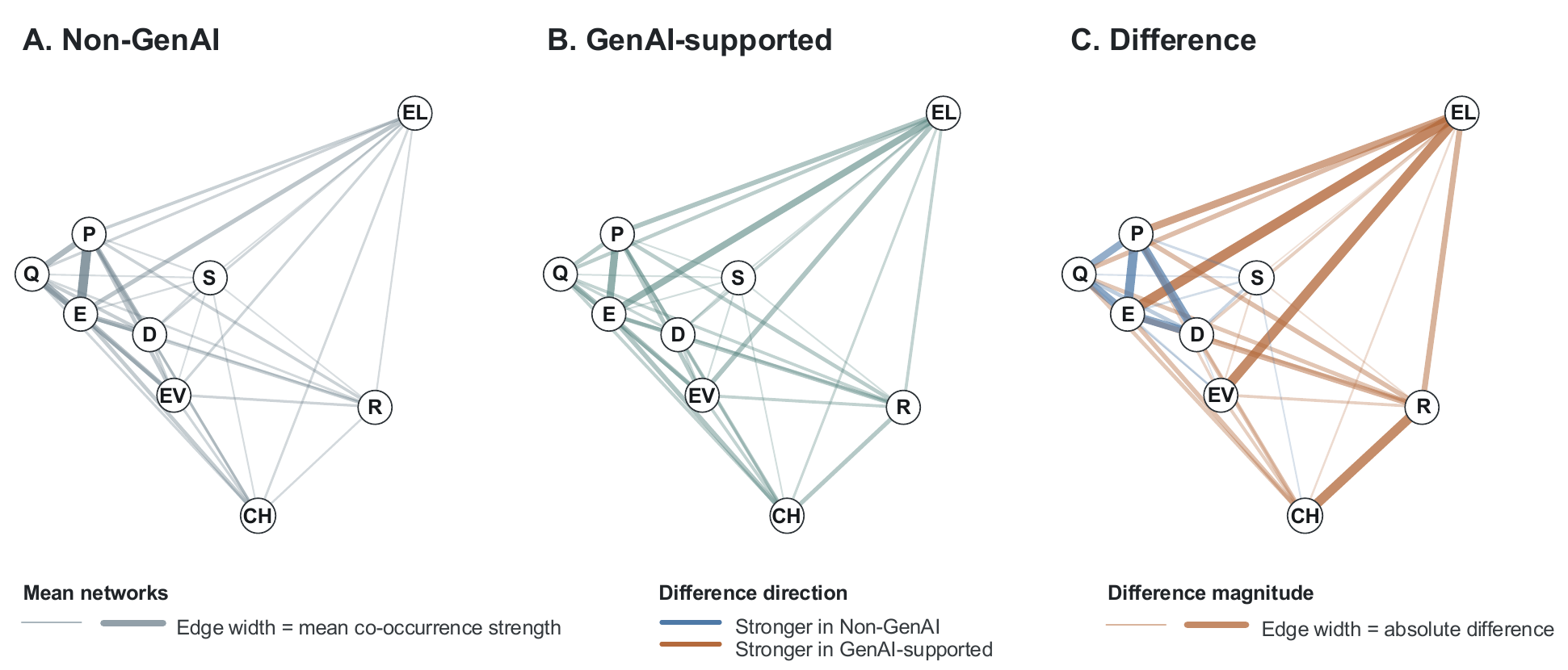}
\caption{Epistemic Network Analysis of collaborative knowledge construction across conditions. Panels show (a) the non-GenAI mean network, (b) the GenAI-supported mean network, and (c) the GenAI-minus-non-GenAI subtraction network. Edge width represents connection strength or, in the subtraction network, the magnitude of the condition difference. Q = Questioning; E = Explanation; EV = Evidence Use; P = Proposal; EL = Evaluation; CH = Challenge; R = Repair; S = Summary; D = Decision.}
\label{fig:rq2-ena}
\vspace{-2mm}
\end{figure*}

Figure~\ref{fig:rq2-ena} presents the condition-level mean networks and the GenAI-minus-non-GenAI subtraction network.

GenAI-supported group sessions had higher scores on the condition-oriented first means-rotated dimension (MR1). The multiple-membership mixed-effects model estimated a GenAI-minus-non-GenAI difference of $b = 0.377$, $SE = 0.051$, 95\% CI [0.277, 0.477], $z = 7.39$, $p < .001$. Model-adjusted MR1 means were 0.189, 95\% CI [0.118, 0.259], for the GenAI-supported condition and $-0.189$, 95\% CI [$-0.259$, $-0.118$], for the non-GenAI condition. The student multiple-membership variance was near zero, while the residual variance was 0.031 ($SD = 0.177$).

The subtraction network showed stronger connections involving evaluation and repair under GenAI support (Table~\ref{tab:rq2-edges}). The largest differences were Explanation--Evaluation ($\Delta = .131$), Challenge--Repair ($\Delta = .129$), and Evidence Use--Evaluation ($\Delta = .119$). In contrast, Questioning--Proposal ($\Delta = -.119$) and Explanation--Decision ($\Delta = -.098$) were stronger in the non-GenAI condition. These edge differences represent descriptive differences in local co-occurrence and were not tested individually.

The magnitude of MR1 separation remained broadly stable across alternative moving-window sizes, task-specific analyses, and leave-one-group-session checks. Estimated condition differences ranged from 0.377 to 0.393 across three-, five-, and seven-message windows and from 0.316 to 0.432 across tasks.

\begin{table}[t]
\centering
\caption{Largest ENA Edge Differences Between Conditions}
\label{tab:rq2-edges}
\footnotesize
\renewcommand{\arraystretch}{1.0}
\setlength{\tabcolsep}{4pt}
\begin{tabular}{lrrr}
\toprule
\textbf{Edge} & \textbf{GenAI} & \textbf{Non-GenAI} & \textbf{$\Delta$} \\
\midrule
Explanation--Evaluation   & .290 & .159 &  .131 \\
Challenge--Repair         & .162 & .032 &  .129 \\
Evidence Use--Evaluation  & .188 & .069 &  .119 \\
Questioning--Proposal     & .150 & .269 & -.119 \\
Proposal--Evaluation      & .183 & .077 &  .106 \\
Explanation--Decision     & .101 & .198 & -.098 \\
\bottomrule
\end{tabular}
\vspace{2pt}
\parbox{\linewidth}{\footnotesize\textit{Note.} $\Delta$ represents the GenAI-supported minus non-GenAI mean edge weight. Positive values indicate stronger connections under GenAI support. Edges are ordered by absolute difference and interpreted descriptively.}
\end{table}

\subsection{RQ3: First-Order Transitions Following GenAI Facilitation}
\label{sec:results-rq3-mixed-transition}

\begin{figure*}[t]
\centering
\includegraphics[width=0.85\textwidth]{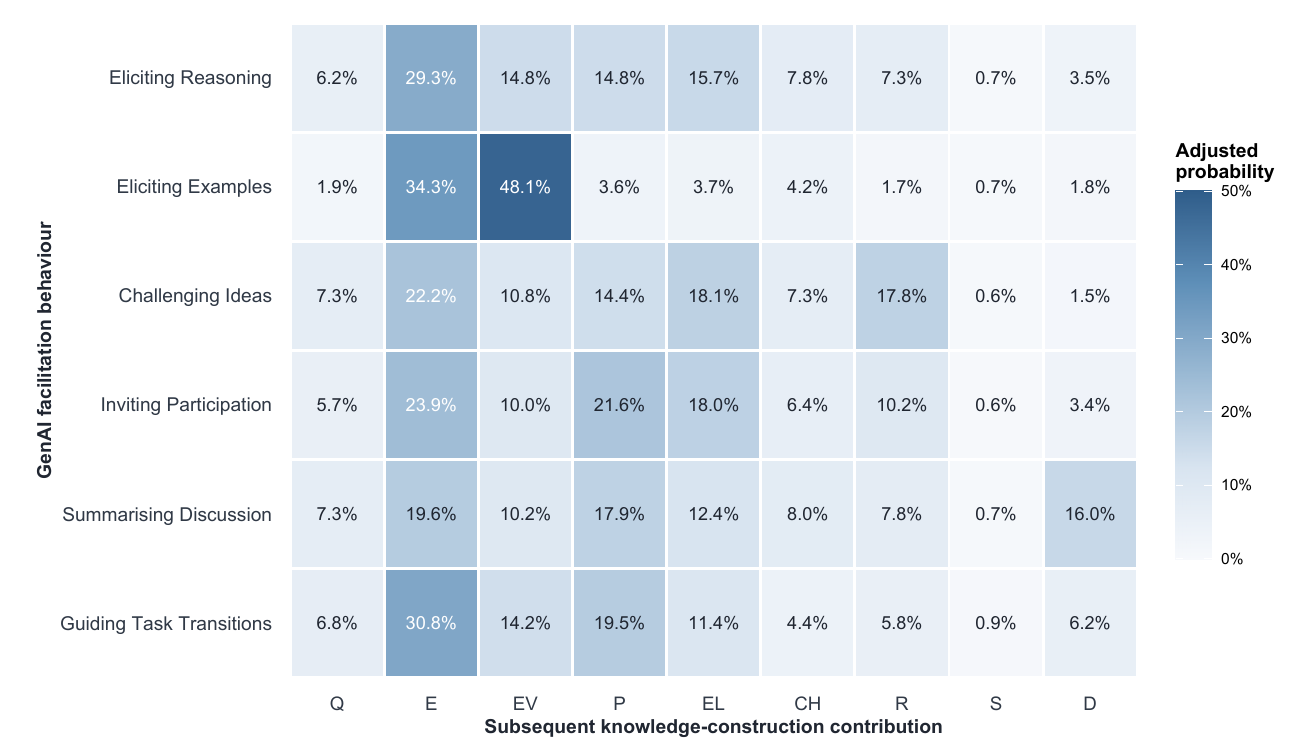}
\caption{Posterior mean probabilities of the first subsequent substantive human knowledge-construction contribution following each GenAI facilitation behaviour. Estimates are from the Bayesian first-order multinomial mixed transition model, controlling for the preceding contribution, task, and session, with random intercepts for group-session and student. Q = Questioning; E = Explanation; EV = Evidence Use; P = Proposal; EL = Evaluation; CH = Challenge; R = Repair; S = Summary; D = Decision.}
\label{fig:rq3-mixed-transition}
\end{figure*}

The Bayesian first-order multinomial mixed transition model included 1,000 facilitation events and converged satisfactorily ($\widehat{R}_{\max}=1.008$; minimum bulk ESS $=1{,}036$; minimum tail ESS $=780$), with no divergent transitions or maximum-treedepth events. Table~\ref{tab:rq3-transitions} reports selected posterior estimates and contrasts, while Figure~\ref{fig:rq3-mixed-transition} presents the full posterior probability profiles. Complete posterior estimates, contrasts, and credible intervals are provided in the Supplementary Materials.\textsuperscript{\ref{fn:supplementary}}

\begin{table*}[t]
\centering 
\caption{Posterior Estimates of Selected First-Order Transitions Following GenAI Facilitation. For each facilitation behaviour, all subsequent contributions whose 95\% credible interval for $\Delta P$ lies entirely above zero are reported. If none meets this criterion, the contribution with the highest $\hat{p}$ is reported.}\label{tab:rq3-transitions}
\footnotesize
\renewcommand{\arraystretch}{1.0}
\setlength{\tabcolsep}{5pt}
\begin{tabular}{l l c c c c}
\toprule
\textbf{Facilitation Behaviour} & \textbf{Subsequent Contribution} & \textbf{$\widehat{p}$} & \textbf{95\% CrI} & \textbf{$\Delta P$} & \textbf{95\% CrI for $\Delta P$} \\
\midrule
Eliciting Reasoning & Explanation & .293 & [.221, .369] & .031 & [-.033, .098] \\
\addlinespace[2pt]
Eliciting Examples & Evidence Use & .481 & [.345, .613] & .361 & [.225, .492] \\
\addlinespace[2pt]
Challenging Ideas & Evaluation & .181 & [.112, .260] & .058 & [.007, .118] \\
                  & Repair & .178 & [.118, .245] & .112 & [.060, .172] \\
\addlinespace[2pt]
Inviting Participation & Proposal & .216 & [.157, .281] & .076 & [.016, .139] \\
                       & Evaluation & .180 & [.112, .258] & .058 & [.004, .120] \\
\addlinespace[2pt]
Summarising Discussion & Decision & .160 & [.094, .232] & .127 & [.072, .193] \\
\addlinespace[2pt]
Guiding Task Transitions & Explanation & .308 & [.231, .389] & .049 & [-.027, .128] \\
\bottomrule
\end{tabular}
\vspace{2pt}
\parbox{\textwidth}{\footnotesize\textit{Note.} $\hat{p}$ denotes the posterior mean adjusted probability; CrI = credible interval. $\Delta P$ denotes the difference between the adjusted probability for the focal facilitation behaviour and the average probability for the same subsequent contribution across the other five behaviours. Figure~\ref{fig:rq3-mixed-transition} presents the full posterior probability profiles.}
\end{table*}

Several facilitation behaviours showed differentiated transition profiles. As shown in Table~\ref{tab:rq3-transitions}, four facilitation behaviours showed at least one positive $\Delta P$ with a 95\% CrI excluding zero. The largest positive contrast was observed for Evidence Use following Eliciting Examples ($\Delta P = .361$, 95\% CrI [.225, .492]). Relative to the average probabilities across the other five facilitation behaviours, Challenging Ideas was associated with higher probabilities of Evaluation and Repair, Inviting Participation with Proposal and Evaluation, and Summarising Discussion with Decision. In contrast, no subsequent contribution met this criterion for Eliciting Reasoning or Guiding Task Transitions, although Explanation was the most probable subsequent contribution following both behaviours. Random-intercept estimates indicated remaining variation in learner contribution tendencies across group sessions and students after accounting for the fixed effects.

\section{Discussion}

This study provides theoretically grounded process evidence about how GenAI facilitation relates to collaborative knowledge construction. The findings suggest that GenAI support was associated not simply with changes in the amount or type of learner activity, but with a redistribution of interactional functions, a reorganisation of how human contributions were connected, and selective alignment between particular facilitation behaviours and subsequent learner activity. This shifts attention from whether GenAI increases participation or produces particular discourse moves towards how its involvement reshapes specific collaborative learning processes.

\subsection{GenAI Facilitation and the Organisation of Collaborative Knowledge Construction}
\label{sec:discussion-organisation}

The distributional findings suggest that the specific GenAI facilitator examined here, instantiated through six dialogue-informed functions, was associated with a shift in the relative composition of learners' knowledge-construction contributions. Evidence Use, Evaluation, Challenge, and Repair had higher adjusted probabilities, while Questioning, Explanation, Proposal, and Decision had lower adjusted probabilities. One possible interpretation is that some interactional functions were redistributed between learners and the facilitator. Because the facilitator itself elicited reasoning, challenged ideas, invited participation, and coordinated progress, its involvement may partly explain the lower relative prominence of questioning and proposing and the greater relative emphasis on examining, contesting, and revising ideas. This extends prior studies showing that GenAI can reshape participation and regulatory patterns in collaborative interaction \citep{feng2025group,zhang_humanai_2027} by showing how such redistribution may be reflected in learners' knowledge-construction activity under this particular facilitation design.

More importantly, the redistribution was accompanied by changes in how human contributions were organised in relation to one another. Under GenAI support, Explanation and Evidence Use were more strongly connected with Evaluation, Proposal was more strongly connected with Evaluation, and Challenge was more strongly connected with Repair. These patterns suggest closer associations among the development, examination, and revision of ideas. By contrast, non-GenAI discussions showed stronger Questioning--Proposal and Explanation--Decision connections, reflecting closer associations among questioning, proposing, explaining, and decision-making. The stronger connections involving Evaluation and Repair may partly reflect their higher relative prevalence under GenAI support. These relational patterns are theoretically important because collaborative knowledge construction depends not only on whether particular contributions occur, but also on how participants take up and connect one another's ideas \citep{suthers2006intersubjective,barron2003smart}. 



Prior work has shown that instructional support can shape patterns of perspective sharing, processing, and elaboration \citep{ouyang2024influence}, while learning analytics research has demonstrated that relational representations can reveal differences that contribution frequencies alone may obscure \citep{swiecki2020assessing}. The present study extends these lines of work by showing that, under the facilitator role examined here, changes in learner contributions were accompanied by changes in the relational organisation of human--human knowledge construction. In particular, stronger coupling around evaluation and revision provides evidence that this facilitation design may reorganise how learners develop, appraise, and revise one another's ideas. These processes are consistent with theoretical accounts of collaborative knowledge construction that emphasise examination, negotiation, and revision of emerging understanding \citep{gunawardena1997analysis,weinberger2006framework}. At the same time, the lower relative prominence of questioning, proposing, explaining, and decision-making in learner discourse means that the observed shift should not be interpreted as uniformly better collaboration. More broadly, these patterns should be understood in relation to the specific instructional treatment through which GenAI was used rather than as general effects of GenAI technology \citep{weidlich2025chatgpt}.

\subsection{Learner Activity around GenAI Facilitation Behaviours}
\label{sec:discussion-facilitation}

The multilevel transition analysis suggests selective alignment between GenAI facilitation behaviours and subsequent learner activity. Several behaviours were followed by knowledge-construction processes that reflected their intended functions, including example elicitation with evidence use, challenges with evaluation and repair, participation prompts with proposal and evaluation, and summaries with decision-making. This pattern is consistent with dialogic accounts of facilitation, in which prompts create opportunities for particular forms of reasoning and engagement rather than determining learner responses \citep{michaels2008deliberative,hennessy2021supporting}. Such opportunities are realised through interaction. From an intersubjective perspective, the meaning and function of a contribution depend on the state of the discussion and on how others take it up, elaborate, contest, or revise it \citep{roschelle1995construction,suthers2006intersubjective,barron2003smart}. This helps explain why alignment was not uniform. Although explanation was common following Eliciting Reasoning and Guiding Task Transitions, neither behaviour was distinctively associated with explanation, and each facilitation behaviour could be followed by multiple forms of learner activity. The realised role of a facilitation move therefore emerges through its interaction with the unfolding discussion rather than from the prompt type alone.

Prior research on conversational agents and dialogic GenAI has commonly characterised facilitation in terms of the interactional functions that prompts are designed to support, such as eliciting reasoning or promoting productive dialogue \citep{tegos2016promoting,tang2026dialogic,yang2026accountable,dearaujo2025collaborative}. The present study extends this work by distinguishing intended facilitation functions from their realised roles within collaborative discourse. By modelling subsequent learner activity while accounting for the preceding discourse state, it shows that intended and realised functions can align, but that this alignment is selective rather than fixed. 

\subsection{Implications for Learning Analytics and GenAI Facilitation in Collaborative Learning}

One implication for learning analytics is that evaluations of GenAI-supported collaboration should avoid relying on a single representation of discourse. Changes in contribution frequencies may not reveal changes in how those contributions are organised or how learner activity develops around specific facilitation behaviours. Prior learning analytics research has similarly shown that relational and temporal representations can reveal process differences that are not visible from frequencies alone \citep{swiecki2020assessing,ouyang2023ai,Wong2026Scaffolding}. Researchers should therefore combine complementary forms of process evidence, with each representation aligned to the theoretical property of collaboration it is intended to capture.

A second implication concerns conceptual coherence across analyses. Collaboration analytics emphasises connecting observable interaction traces with educationally meaningful constructs \citep{martinez2021you}. When multiple analytical approaches are used, they should be grounded in a common theoretical representation so that their findings can be interpreted in relation to the same learning process. In the present study, collaborative knowledge construction provided this shared representation across distributional, relational, and transition-based evidence. Without such grounding, methodological sophistication may produce multiple analytical outputs without a coherent account of what they collectively imply about learning.

A third implication is that GenAI facilitation should be evaluated through the learner processes that develop around it rather than through the intervention alone. Delivering a theoretically appropriate prompt does not establish that the intended collaborative process occurred. The selective alignment observed between some facilitation behaviours and subsequent learner activity shows how learning analytics can provide process-level evidence about whether support is functioning as intended. This shifts evaluation from what the system delivered towards what became visible in the subsequent collaborative process and provides a more actionable basis for refining facilitation.

For system design, the findings also suggest that support should target particular collaborative needs without unnecessarily displacing learner initiative. Under GenAI support, learner contributions were more likely to involve evaluation, challenge, and revision, but less likely to involve questioning, proposing, and decision-making. The design goal should therefore not be to maximise any single form of productive activity, but to support processes that are currently needed while preserving opportunities for learners to initiate, develop, and close their own lines of reasoning. Learning analytics could support such process-informed decision making through a feedback loop in which the system identifies the current state of collaborative knowledge construction, provides targeted facilitation, and uses subsequent learner activity to inform later support. The transition patterns identified here provide candidate signals for such iterative adaptation rather than fixed rules for intervention selection.

 
\subsection{Limitations and Future Work}

Several limitations should be considered. First, the two conditions were implemented on different platforms, whose interfaces and interaction affordances may have influenced learner activity, limiting the extent to which between-condition differences can be attributed specifically to GenAI facilitation. Future studies should compare conditions within the same platform. Second, the findings reflect relatively short, text-based activities and a specific GenAI facilitator design, limiting their generalisability to other learning contexts and agent designs. Characteristics such as the facilitator's persona or interaction style may also influence how facilitation functions are taken up by learners \citep{jin2026machines}. Third, the transition analysis characterised local patterns of learner activity following different facilitation behaviours rather than establishing causal effects. Because the facilitator responded adaptively to the ongoing discussion, the observed patterns should be interpreted as conditional associations between facilitation events and subsequent knowledge-construction activity. Experimental manipulation of facilitation strategies could provide stronger evidence about their effects on learner interaction. Finally, the analysis represented collaborative discourse through a finite set of mutually exclusive contribution categories. Although this enabled systematic comparison across distributional, relational, and transition-based perspectives, some interactional nuance may not be captured by a primary-label representation. Future work could extend the analysis using multi-label coding or additional behavioural and multimodal data. Further research should also examine how collaborative knowledge-construction patterns relate to group performance and identify when GenAI facilitation offers benefits beyond human-only collaboration.

\section{Conclusion}
\label{sec:conclusion}

As GenAI systems are increasingly designed to participate in collaborative learning, understanding their role requires attention to how they reshape the processes through which knowledge is constructed. Drawing on 48 synchronous group sessions, this study combined distributional, relational, and multilevel transition analyses of human-authored discourse and GenAI facilitation. GenAI support was associated with a shift in the relative composition of learners' knowledge-construction contributions towards evidence use, evaluation, challenge, and repair, alongside a relational reorganisation characterised by stronger connections around evaluation and revision. Multilevel transition analysis further showed selective alignment between particular facilitation behaviours and subsequent learner activity, rather than uniform mappings between prompts and responses. These findings show how process-oriented learning analytics can reveal how GenAI facilitation becomes embedded in collaborative knowledge construction, providing theoretically grounded evidence for evaluating facilitation processes and informing the refinement of GenAI support.

\phantomsection

\section*{AI-Use Disclosure}
ChatGPT (OpenAI GPT-5.6) was used to support language refinement, manuscript structuring, and consistency checks. 

\phantomsection

\printbibliography

\end{document}